\documentclass[aps,prl,twocolumn,floatfix,altaffilletter,superscriptaddress,preprintnumbers, tightenlines,showpacs,showkeys,nofootinbib,notoccite]{revtex4-1}
\usepackage[utf8]{inputenc}
\usepackage[colorlinks=true,citecolor=blue,linkcolor=blue]{hyperref}
\usepackage[normalem]{ulem}
\usepackage{amsmath,amssymb, mathrsfs,esvect}
\usepackage{epsfig}
\usepackage{graphicx}               
\usepackage{url}
\usepackage{color}
\usepackage{slashed}
\usepackage{multirow}
\usepackage{placeins}
\usepackage[dvipsnames]{xcolor}
\usepackage{epstopdf}
\usepackage{soul}
\usepackage{tikz}
\usepackage[capitalise, english]{cleveref}
\usepackage{siunitx}
\usepackage{xspace}
\usepackage{booktabs}
\usetikzlibrary{trees}
\usetikzlibrary{decorations.pathmorphing}
\usetikzlibrary{decorations.markings}
\newcommand\myshade{80}
\colorlet{mylinkcolor}{Blue}
\colorlet{mycitecolor}{Red}
\colorlet{myurlcolor}{violet}

\newcommand{\beq}{\begin{eqnarray}}
\newcommand{\eeq}{\end{eqnarray}}

\hypersetup{
	linkcolor  = mylinkcolor!\myshade!black,
	citecolor  = mycitecolor!\myshade!black,
	urlcolor   = myurlcolor!\myshade!black,
	colorlinks = true
}

\definecolor{lime}{HTML}{A6CE39}
\DeclareRobustCommand{\orcidicon}{\hspace{-1mm}
	\begin{tikzpicture}
		\draw[lime, fill=lime] (0,0) 
		circle [radius=0.16] 
		node[white] {{\fontfamily{qag}\selectfont \tiny \,ID}};
		\draw[white, fill=white] (-0.0525,0.095) 
		circle [radius=0.007];
	\end{tikzpicture}
	\hspace{-3mm}
}

\foreach \x in {A, ..., Z}{\expandafter\xdef\csname orcid\x\endcsname{\noexpand\href{https://orcid.org/\csname orcidauthor\x\endcsname}
		{\noexpand\orcidicon}}
}

\allowdisplaybreaks
\begin{document}

\title{Swallowed by the Sun: Neutrino Signals from Dark Matter Absorption}
\author{Sulagna Bhattacharya\orcidA}
\email{sulagna@theory.tifr.res.in}
\affiliation{Tata Institute of Fundamental Research, Homi Bhabha Road, Mumbai 400005, India}
\author{Anupam Ray\orcidB}
\email{anupam.ray@queensu.ca}
\affiliation{The Arthur B. McDonald Canadian Astroparticle Physics Research Institute, Department of Physics, Engineering Physics, and Astronomy, Queen’s University, Kingston, ON, K7L3N6, Canada}
\affiliation{Perimeter Institute for Theoretical Physics, Waterloo, ON, N2L2Y5, Canada}

\date{\today}
\begin{abstract}
We introduce dark matter absorption on celestial bodies as a novel probe for dark matter detection. Dark matter particles from the Galactic halo, while transiting through the solar interior, can be absorbed by solar electrons via $\chi + e \to \nu + e$, producing a mono-energetic neutrino with energy set by the dark matter mass -- a sharp spectral signature pointing directly at the Sun and detectable at terrestrial neutrino observatories. We search for this neutrino line with Super-Kamiokande and IceCube data and find no statistically significant excess from the solar direction, placing significant constraints on the dark matter absorption cross section across the MeV--GeV mass range. This absorption mechanism is notably distinct from the canonical solar capture-annihilation paradigm in two key respects: it produces a signal even for non-annihilating dark matter, and remains efficient well below the $\sim 4$ GeV evaporation threshold that renders conventional solar searches insensitive to sub-GeV candidates. We further demonstrate that future observations of cold neutron stars with next-generation telescopes provide strong and complementary sensitivity to this absorption mechanism, probing parameter space inaccessible to solar searches. Taken together, our results establish stellar absorption as a powerful new window to hunt for dark matter.
\end{abstract}

\maketitle
\begin{figure}[t]
    \centering
    \includegraphics[width=0.95\linewidth]{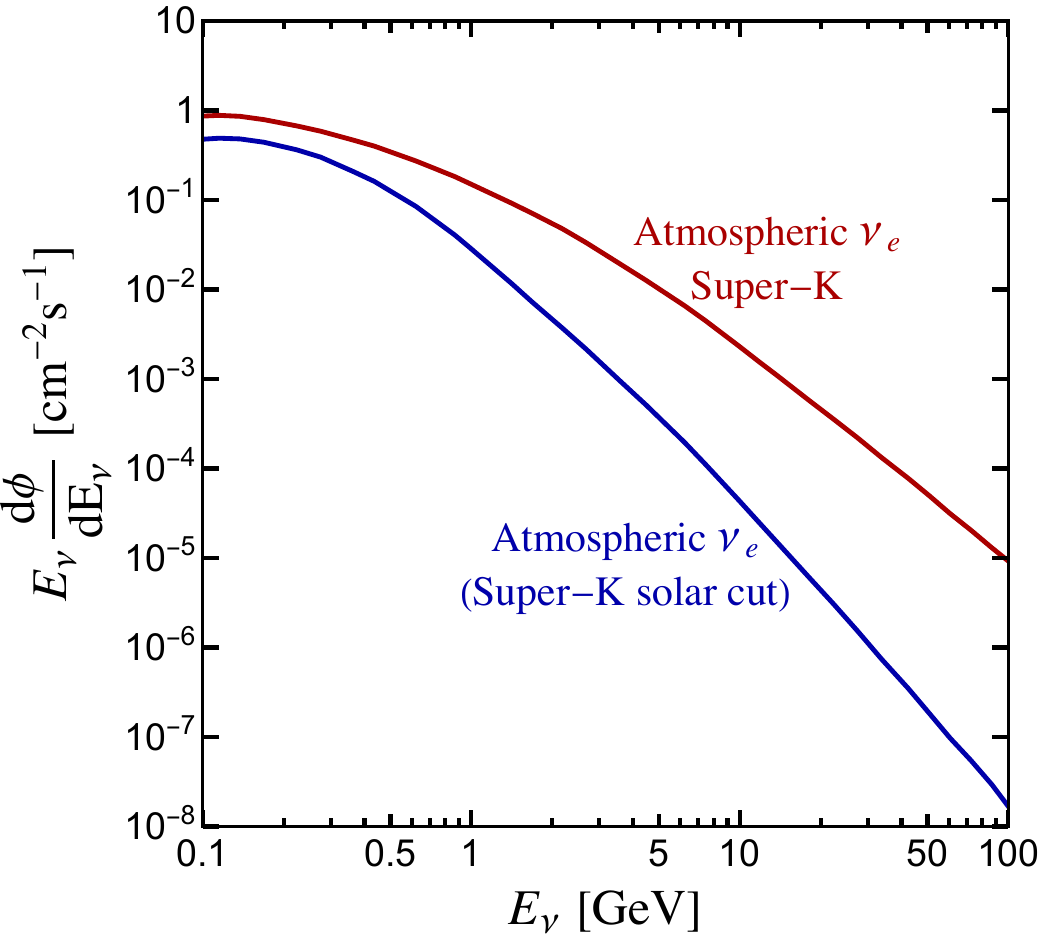}
    \caption{(\textcolor{red}{Red}) Atmospheric $\nu_e$ background at the location of Super-Kamiokande as a function of neutrino energy, integrated over all arrival directions, which constitutes the dominant background in our analysis~\cite{Super-Kamiokande:2015qek}. (\textcolor{blue}{Blue}) Atmospheric $\nu_e$ background after applying the solar angular cut, retaining only neutrinos arriving from the solar direction. See text for further details.}
    \label{fig:flux_bkg}
\end{figure}
\begin{figure}[t]
    \centering
    \includegraphics[width=0.95\linewidth]{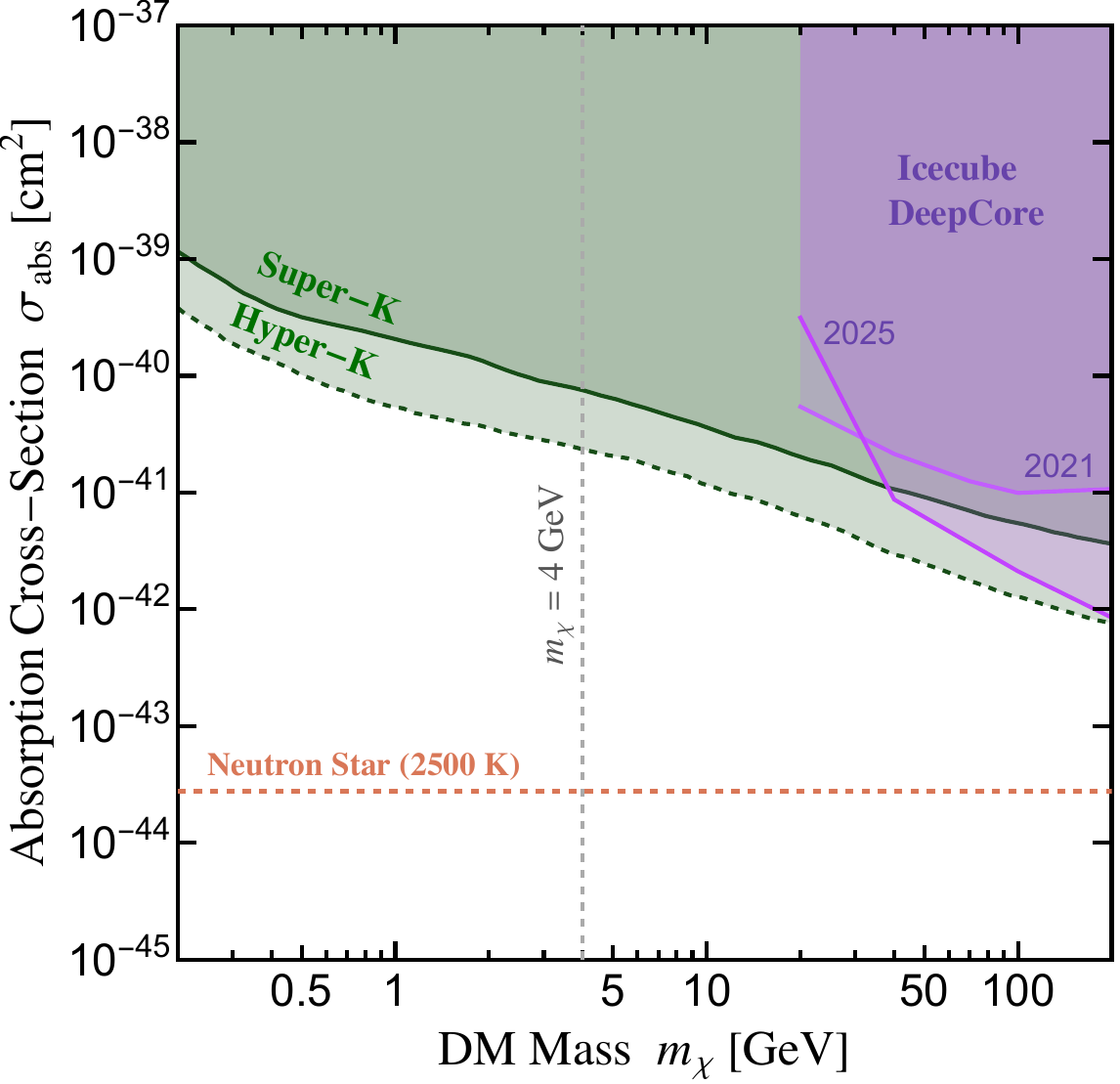}
    \caption{Constraints on the dark matter--electron absorption cross section $\sigma_{\rm abs}$ as a function of the dark matter mass $m_\chi$ at 90\% CL. The \textcolor{green!50!black}{green} solid (dashed) line shows the exclusion limit derived from Super-Kamiokande data (Hyper-Kamiokande projection) for a 22.5 (187) kton fiducial mass and 10-year exposure. The \textcolor{violet}{violet} solid lines show the constraints from the IceCube DeepCore 2021 and 2025 datasets. The \textcolor{orange}{orange} dashed line shows the projected sensitivity from future observation of a cold neutron star (with temperature $T_* = 2500$ K and radius $R_* = 11.6$\,km). In minimal realizations, bounds from the instability of $\chi$ can exclude the entire parameter space shown. See text for details.}
    \label{fig:result}
\end{figure}

\textbf{\emph{Introduction:}} The nature of dark matter (DM) remains one of the most compelling open questions in fundamental physics. Despite overwhelming gravitational evidence for its existence, its non-gravitational interactions as well as particle identity have so far eluded detection. Decades of dedicated terrestrial searches, from direct-detection experiments employing ultra-pure crystal bolometers and liquid noble-gas time projection chambers to collider searches at the LHC, have yet to yield a confirmed signal~\cite{Cirelli:2024ssz}. This null landscape has motivated a growing community~\cite{Boddy:2022knd,Baryakhtar:2022hbu,Bramante:2023djs} to look beyond the laboratory and ask: can astrophysical environments serve as detectors in their own right?\\
Stars, it turns out, are extraordinarily well-suited for this role. With radii spanning hundreds of thousands of kilometers, lifetimes stretching across billions of years, and interiors packed with $\sim 10^{57}$ target nuclei, stars are natural, gigantic DM detectors. The diverse physical conditions found across different stellar populations makes them sensitive to an extraordinarily broad range of DM masses, interaction types, and couplings. They are especially powerful in mass regimes where terrestrial searches lose their grip — both at the heavy end, where the dwindling number density of massive particles renders direct detection hopeless and at the light end, where the vanishingly small recoil energies challenge even the most sensitive laboratory detectors.\\
The standard entry point of stars in DM phenomenology is the capture process~(see \textit{e.g.},~\cite{Press:1985ug,Gould:1987ir,Gould:1987ju,Bertone:2007ae,Kouvaris:2007ay,McDermott:2011jp,Bramante:2013hn,Bell:2013xk,Garani:2017jcj,Garani:2018kkd,Dasgupta:2020dik,Bramante:2023djs,Dasgupta:2019juq,Acevedo:2019agu,Dasgupta:2020mqg,Ray:2023auh,Bhattacharya:2023stq,McKeen:2023ztq,Ema:2024oce,Bhattacharya:2024pmp,Basumatary:2024uwo, Bhattacharya:2025xko}). As DM particles from Galactic halo stream through the stellar interior, they scatter off nuclei, lose energy, and become gravitationally bound. The captured DM population then thermalizes in the stellar core via subsequent collisions, accumulates, and eventually annihilates — producing neutrinos that escape freely and can be detected at Earth. The Sun, as our nearest star, offers the most constrained and well-studied realization of this picture: its proximity, well-measured interior profile, and the directional sensitivity of neutrino telescopes make it an ideal laboratory. This has underpinned decades of solar DM searches, yielding leading constraints from neutrino experiments such as IceCube~\cite{IceCube:2012ugg,IceCube:2016dgk,IceCube:2021xzo,IceCube:2025fcu} and Super-Kamiokande~\cite{Super-Kamiokande:2004pou,Super-Kamiokande:2011wjy,Super-Kamiokande:2015xms}. Similar constraints on DM interactions have also been obtained from other neutrino telescopes, including ANTARES~\cite{ANTARES:2013vvr,ANTARES:2016xuh, ANTARES:2026ihe},  Baikal-NT200~\cite{Baikal:2014cpb}, BAKSAN~\cite{Boliev:2013ai}, and KM3NeT~\cite{KM3NeT:2024xca}.\\
In this work, we move beyond the canonical picture and introduce a novel mechanism, dark matter absorption on solar nuclei/electrons, qualitatively distinct from the canonical capture-annihilation paradigm and sensitive to an entirely new region of DM parameter space. Rather than scattering elastically and thermalizing in the stellar core, a DM particle can be absorbed by a stellar nucleon or electron, producing a neutrino in a single interaction, schematically, $\chi + n/e \to \nu + n/e$. No thermalization, no annihilation, no buildup of a captured population; the signal is produced at the moment of interaction. The resulting neutrinos escape the solar interior freely, arriving at the Earth as a mono-energetic flux whose energy is set by the DM mass — a distinctive signature pointing directly at the Sun, and detectable at neutrino observatories such as IceCube~\cite{IceCube:2016zyt} and Super-Kamiokande~\cite{Super-Kamiokande:2002weg}. Here it is worth pointing out that DM absorption has been previously studied \textit{primarily} in the context of terrestrial direct searches, where its kinematic advantage over elastic scattering has been exploited to significantly extend the sensitivity to lighter DM masses~\cite{Dror:2019onn,Dror:2019dib,Dror:2020czw,Li:2022kca,Ge:2022ius,Ge:2024euk,Ma:2024tkt}. More recently, several other approaches, including SN1987A cooling, charged-lepton searches at Super-Kamiokande, and geochemical as well as radiochemical searches have also emerged as powerful probes of DM absorption~\cite{Manzari:2025jbc,Lin:2025mez,Ishidoshiro:2026xga,Bell:2026tqw}, though their reach is limited to dark matter masses well below the range probed here.\\
The dark matter absorption mechanism, introduced here, is not merely a variant of the standard picture; it opens a new scientific territory in at least two important respects. First, the process generates a neutrino signal even for non-annihilating dark matter, a theoretically well-motivated scenario~\cite{Petraki:2013wja,Zurek:2013wia} for which the capture-annihilation framework produces no signal at all. Second, it probes DM masses well below the GeV scale, a mass range that remains fundamentally inaccessible to the solar capture-annihilation picture~\cite{Gould:1987ju,Garani:2021feo}. The key reason is thermal evaporation.
In the canonical framework, DM lighter than $\sim 4$ GeV cannot be probed because such light DM, while thermalizing in the solar core, gains enough energy from collisions with the hot solar targets to escape the gravitational potential of the Sun before it can annihilate~\cite{Gould:1987ju,Garani:2021feo}. Absorption sidesteps this entirely: since the signal is produced at the first interaction, evaporation is irrelevant, and the process remains efficient for much lighter masses, well below the evaporation threshold. This is particularly timely too given the surging interest in sub-GeV dark matter, which is actively targeted by a new generation of low-threshold direct-detection experiments and naturally arises in well-motivated models featuring dark photons, light mediators, or asymmetric dark matter~\cite{Battaglieri:2017aum,Essig:2022dfa}.\\
Having established the key advantages of the absorption mechanism, we now turn to its observable consequences. The primary signal, as mentioned before, is a flux of mono-energetic neutrinos from the direction of the Sun. Each absorption event produces exactly one neutrino with a precisely determined energy, giving rise to a sharp spectral line that carries a direct imprint of the DM mass. Since neutrinos escape the solar interior essentially unimpeded, they arrive at terrestrial detectors as clean messengers of the underlying process. In the following, we calculate the neutrino flux arising from this process and their energy spectrum.\\
\textbf{\emph{Neutrino Flux and Spectrum:}} We now estimate the neutrino flux and energy spectrum arising from DM absorption on stellar targets. For concreteness, we focus on absorption on solar electrons, though the conclusions carry over straightforwardly to nucleons and other celestial bodies.\\
The neutrino emission rate is essentially equal to the number of transiting DM particles as each encounter between an orbiting DM particle and a solar electron produces exactly one neutrino. This is given by~\cite{Gould:1987ir,Ray:2023auh}
\begin{equation}
    \Gamma_{\rm abs} = \sqrt{\frac{8}{3 \pi}}  \frac{\rho_{\chi}}{m_{\chi}} N_e \textrm{Min} \left[\sigma_{\rm abs}, \frac{\pi R^2}{N_e}\right] \bar{v} \left(1+\frac{3v^2_{\rm esc}}{2 \bar{v}^2}\right)\,,
\end{equation}
where $\rho_{\chi} = 0.3$~GeV/cm$^3$ is the local DM density, $m_{\chi}$ is the DM mass, $N_e$ is the total number of electrons in the Sun, $\sigma_{\rm abs}$ is the DM-electron absorption cross section, $R$ is the solar radius, $\bar{v} = 220$~km/s is the mean DM velocity in the Galactic halo, and $v_{\rm esc} = 618$~km/s is the escape velocity at the solar surface. The $\text{Min}[\cdot]$ factor accounts for the geometric saturation of the cross section: when $\sigma_{\rm abs}$ exceeds the per-electron geometric area $\pi R^2 / N_e$, the Sun becomes optically thick and all of the transiting DM particles get absorbed. In deriving this, we assume a Maxwell-Boltzmann distribution for the DM particles in the Galactic halo and the solar electron density profile is taken from the standard solar model~\cite{Magg:2022rxf,Nguyen:2025ygc}.\\
We next turn our attention to the energy spectrum of the emitted neutrinos. Since the DM moves non-relativistically in the Galactic halo and collides with the solar electrons at rest, the kinematics are entirely fixed by the masses of the initial state particles.  Applying energy and momentum conservation, the emitted neutrino carries a precisely determined energy
\begin{equation}
E_\nu = \frac{m_\chi(m_\chi + 2m_e)}{2(m_\chi+m_e)}\,.
\end{equation}
Unlike elastic scattering, where the DM survives and only a fraction of its kinetic energy is transferred, here the DM is completely absorbed and its entire rest-mass energy is converted into the outgoing neutrino and recoiling electron. In the limit $m_\chi \gg m_e$, the neutrino energy reduces to $E_\nu = m_\chi/2$, and the remaining half of the DM rest-mass energy is carried away by the recoiling electron. This is qualitatively distinct from the canonical capture-annihilation picture: even in the simplest case of direct annihilation $\chi\chi \rightarrow \nu\bar{\nu}$, the neutrino is emitted at $E_\nu = m_\chi$, not $m_\chi/2$, while for annihilation through a decay chain the spectrum becomes broad and continuous, washing out any sharp spectral feature. In the opposite limit $m_\chi \ll m_e$, one finds $E_\nu \simeq m_\chi$, which numerically coincides with the direct annihilation result, though the two arise from entirely different kinematic configurations.\\
This mono-energetic neutrino line is precisely the kind of signal that neutrino telescopes are optimally suited to search for. In the following, we assess the sensitivity of Super-Kamiokande and IceCube to this signal, exploiting their complementary energy thresholds  to cover a broad range of DM masses.\\
\textbf{\emph{Super-Kamiokande Analysis:}} Super-Kamiokande (Super-K) is a water Cherenkov detector located in the Kamioka mine in Japan, with a fiducial mass of 22.5 kton of ultra-pure water~\cite{Super-Kamiokande:2002weg}. With an energy resolution of $\lesssim 10\%$, an angular resolution ranging from $\sim 90^\circ$ to $2^\circ$ across the $0.1$--$100$ GeV neutrino energy range, and full-sky coverage, it is one of the most capable detectors for neutrino signals from solar system sources — a capability that has recently been exploited in a growing number of recent DM searches~\cite{Pospelov:2023mlz,Krishna:2025ncv,Nguyen:2025ygc}.\\
The dominant background for our search at Super-Kamiokande is the atmospheric neutrino flux. Atmospheric neutrinos are produced in cosmic-ray interactions with nuclei in the upper atmosphere, yielding a broad, isotropic flux of $\nu_\mu$ and $\nu_e$ that spans several decades in energy and constitutes an irreducible background for any neutrino telescope. Fig.\,\ref{fig:flux_bkg} (\textcolor{red}{red} line) shows the total atmospheric neutrino flux (isotropic flux integrated over all arrival directions) used in this analysis, taken from~\cite{Super-Kamiokande:2015qek}. While we focus on the $\nu_e$ channel here, an analogous analysis in the $\nu_\mu$ channel can be incorporated in a straightforward extension of this work.
Since our signal originates from the direction of the Sun, imposing a solar angle cut on the atmospheric neutrino flux is the natural and appropriate strategy. We implement this by multiplying the per-steradian flux of Ref.~\cite{Super-Kamiokande:2015qek} (see Fig.\,\ref{fig:flux_bkg} \textcolor{red}{red} line) by
\begin{equation}
2\pi \int_0^{\delta\theta_\mathrm{tot}(E_\nu)} d\theta \sin\theta = 4\pi \sin^2\left(\frac{\delta\theta_\mathrm{tot}(E_\nu)}{2}\right),
\end{equation}
where $\delta\theta_\mathrm{tot}(E_\nu)$ is the total angular cut set by the detector angular resolution at neutrino energy $E_\nu$, adapted from Ref.~\cite{Krishna:2025ncv}. For $\nu_e$, it varies from $\sim 90^\circ$ at $E_{\nu} = 0.2$ GeV to $\sim 5^\circ$ at $E_{\nu} = 100$ GeV~\cite{Krishna:2025ncv}, reflecting that  higher DM masses, which produce higher-energy neutrinos, are increasingly more effective at rejecting the atmospheric background. This solar cut essentially ensures that only the flux arriving from the solar direction enters our analysis, with the diffuse atmospheric background outside the cone discarded entirely. Fig.\,\ref{fig:flux_bkg} (\textcolor{blue}{blue} line) shows the resulting atmospheric flux after the solar angle cut, which we use throughout the remainder of our analysis, alongside the total isotropic flux (\textcolor{red}{red} line) for comparison.\\
With the background neutrino flux in hand, we now calculate the number of background neutrino events in the energy range $[E_\nu^\mathrm{min}, E_\nu^\mathrm{max}]$ as
\begin{equation}
N_\nu^\mathrm{bkg} = \int_{E_\nu^\mathrm{min}}^{E_\nu^\mathrm{max}} dE_\nu  \frac{d\Phi_\nu}{dE_\nu}  \sigma_{\nu\mathrm{H_2O}}(E_\nu) N_{\mathrm{H_2O}} T,
\end{equation}
where $d\Phi_\nu/dE_\nu$ denotes the atmospheric neutrino flux after the solar angular cut, $\sigma_{\nu\mathrm{H_2O}}(E_\nu)$ is the neutrino--water cross section taken from Ref.~\cite{Zhou:2023mou}, $N_{\mathrm{H_2O}}$ is the number of water molecule in the fiducial mass of 22.5 kton of ultra-pure water, and  $T$ is the exposure time, which we take to be 10 years.\\
Since the absorption signal is a mono-energetic line at $E_\nu \simeq m_\chi/2$, the number of signal neutrino events is
\begin{equation}
N_\nu^\mathrm{sig} =  \frac{\Gamma_{\rm abs}}{4 \pi D^2} \int_{E_\nu^\mathrm{min}}^{E_\nu^\mathrm{max}} dE_{\nu} \frac{1}{3} \delta [E_{\nu} - m_{\chi}/2] \sigma_{\nu\mathrm{H_2O}}(E_\nu) N_{\mathrm{H_2O}} T,
\end{equation}
where $D$ is the Earth-Sun distance and the factor of $1/3$ accounts for the survival probability of the produced $\nu_e$ after flavor oscillations over the Earth-Sun baseline. The delta function encodes the mono-energetic nature of the signal and the integral over the energy window $[E_\nu^{\rm min}, E_\nu^{\rm max}]$ simply evaluates the integrand at $E_\nu = m_\chi/2$. For a given DM mass of $m_{\chi}$, $E_\nu^{\rm min} = 0.4 m_{\chi}$ and $E_\nu^{\rm max} = 0.6m_{\chi}$, corresponding to a $\pm 20\%$ window around $E_\nu \simeq m_\chi/2$ that captures the full signal within twice the detector energy resolution~\cite{Super-Kamiokande:2015qek}.\\
Finally, having computed both the signal and background event counts, we derive constraints on the DM absorption cross section $\sigma_{\rm abs}$ by requiring that the signal does not overproduce neutrino events relative to the observed atmospheric background. Assuming Poisson-distributed event counts, we set a 90\% CL upper limit by requiring
\begin{equation}
\sum_{k=N_\nu^\mathrm{sig}+N_\nu^\mathrm{bkg}}^{\infty} \frac{\lambda^k e^{-\lambda}}{\Gamma(k+1)} \leq 0.10,
\end{equation}
where $\lambda = N_\nu^\mathrm{bkg}$ is the expected number of atmospheric background events in the signal energy window. In the absence of any excess from the direction of the Sun, this procedure yields the 90\% CL exclusion limit in the $(\sigma_{\rm abs}, m_\chi)$ plane, which constitutes the main result of this work (see Fig.~\ref{fig:result} solid \textcolor{green!50!black}{green} line). We additionally project the sensitivity of Hyper-Kamiokande (Hyper-K), the next-generation successor to Super-K with a fiducial mass of 187 kton~\cite{Hyper-Kamiokande:2018ofw}, using the same 10-year exposure. Owing to its significantly larger target volume, Hyper-K is expected to improve upon the Super-K limits by approximately half an order of magnitude across the full DM mass range considered (see Fig.~\ref{fig:result} dashed \textcolor{green!50!black}{green} line). Crucially, both constraints cover a broad swath of parameter space in the $(\sigma_{\rm abs}, m_\chi)$ plane, extending well below the $\sim 4$ GeV evaporation threshold — the fundamental barrier that renders conventional solar searches blind to sub-GeV dark matter, demonstrating that the absorption mechanism opens a genuinely new window on this mass range. Looking ahead, precise measurements of the low-energy atmospheric neutrino flux at upcoming experiments, such as, DUNE~\cite{DUNE:2020ypp} and JUNO~\cite{JUNO:2015zny}, can extend the reach of this search to even lighter DM masses.\\
\textbf{\emph{IceCube Analysis:}} IceCube is a cubic-kilometer neutrino detector deployed at the South Pole, sensitive to higher energy neutrinos through detection of Cherenkov radiation from charged particles produced in neutrino interactions~\cite{IceCube:2016zyt}. Its DeepCore sub array extends the sensitivity down to $\sim 10$ GeV, overlapping partly with the Super-K energy range and allowing the two detectors to cover complementary DM mass windows.\\
Among the available IceCube searches, we consider the 2021 IceCube DeepCore dataset~\cite{IceCube:2021xzo}, a dedicated search for mono-energetic neutrinos from the direction of the Sun using 6.75 years of data over an energy range of $\sim 10$--$100$ GeV. No statistically significant excess above the expected atmospheric neutrino background was found, resulting in upper limits (90\% CL) on the neutrino event rate as a function of neutrino energy. We recast these published upper limits~\cite{IceCube:2021xzo} into constraints on the DM absorption cross section $\sigma_{\rm abs}$, by requiring, for each DM mass, the predicted number of signal events $N_\nu$ does not exceed the published upper limit on the event rate at that energy. The resulting constraints on the absorption cross-section is shown in Fig.~\ref{fig:result} (solid \textcolor{violet}{violet} line) and it spans from 20 GeV to 200 GeV, complementing the Super-K bounds at higher dark matter masses. \\

Here we note an important yet subtle point: in the overlapping dark matter mass range, or equivalently the overlapping neutrino energy range, Super-Kamiokande provides stronger/comparable constraints than IceCube DeepCore, despite being substantially smaller in fiducial volume. This can be traced to the superior angular resolution of Super-K, which enables a tighter solar angle cut and hence a correspondingly more efficient rejection of the atmospheric neutrino background. We additionally perform a similar recast using the recent IceCube DeepCore 2025 dataset~\cite{IceCube:2025fcu} (9.3 years of data), which benefits from a larger exposure as well as improved event selection, yielding a much stronger exclusion limit for $m_\chi \gtrsim 30$ GeV (see Fig.~\ref{fig:result} solid \textcolor{violet}{violet} line). We restrict our analysis to DM masses up to 200 GeV, producing neutrinos of energy up to 100 GeV, since at higher energies neutrinos are increasingly absorbed or degraded by interactions with the solar medium before even escaping\,\cite{Barger:2007xf}.\\
\textbf{\emph{Solar neutrino Analysis:}} We further extend our analysis to lower DM masses by considering lower-energy neutrinos. In this energy range, the dominant background is no longer the atmospheric neutrino flux but rather the solar neutrino flux itself — an intense, irreducible background of neutrinos produced in nuclear reactions in the solar core~\cite{Bahcall:2004pz}. The solar neutrino spectrum comprises several distinct components: the low-energy $pp$ flux, which extends up to $\sim 0.42$ MeV and constitutes the most abundant component, followed by the $pep$, $^7\mathrm{Be}$, $^{13}\mathrm{N}$, $^{15}\mathrm{O}$, and $^{17}\mathrm{F}$ contributions at intermediate energies, and the higher-energy $^8\mathrm{B}$ and $hep$ fluxes extending up to $\sim 15$ MeV and $\sim 18$ MeV respectively~\cite{Bahcall:2004pz}. Each of these components constitutes a background in the energy window relevant to DM absorption at the corresponding mass scale. We find however that the corresponding solar neutrino fluxes in these energy ranges are so overwhelming that it exceeds the expected absorption signal by many orders of magnitude, rendering any sensitivity in this regime unachievable with current detectors.\\
\textbf{\emph{Stellar Probes Beyond the Sun:}} While we have focused on the Sun in this analysis, other celestial bodies, neutron stars  in particular, can offer a complementary and powerful probe of DM absorption. As DM is absorbed in the interior of a compact star, the resulting final-state particles (both $e$ and $\nu$ here) get trapped by the dense stellar medium, thermalize, and deposit their energy through repeated collisions. This energy deposition heats the star above the temperature it would otherwise reach through cooling alone, producing an observable excess in the thermal emission of old, cold neutron stars. The magnitude of this heating is set by the total power deposited, which is essentially the rate at which DM is absorbed multiplied by the total energy of each absorbed DM particle, \textit{i.e.}, its rest-mass energy plus the kinetic energy acquired during gravitational in-fall. Schematically, the heating rate is $\dot{E} = \Gamma_\mathrm{abs} \times \gamma\, m_\chi$, where $\gamma = (1-v^2_{\rm esc}/c^2)^{-1/2} \sim 1.3$ with $v_{\rm esc}$ denotes the escape velocity at the neutron star surface. Throughout our analysis, we adopt the BSK-20-1\,\cite{Goriely:2010bm} equation of state for the neutron star, which yields a canonical neutron star with mass $M_{\rm NS} = 1.52\, M_\odot$, radius $R_{\rm NS} = 11.6$ km, and total number of electrons $N_e \approx 8 \times 10^{55}$, roughly $5\%$ of the total baryon number~\cite{Garani:2018kkd}. Comparing this resulting heating rate against the cooling luminosity, we find that the DM-absorbed heating does not exceed the cooling rate even for the coldest observed neutron star, PSR J2144-3933 $(T_{\rm *} = 2.85~\textrm{eV}\sim 33000\,\rm K)$ where $T_*$ denotes the surface temperature~\cite{Guillot:2019ugf,Raj:2024kjq,Ema:2024wqr}. Consequently, no exclusion limit can be placed with current observations.\\
Future observations of cold neutron stars, however, hold significant promise. A neutron star with a surface temperature of $T_* \sim 2500$ K, potentially detectable with the James Webb Space Telescope (JWST) or next-generation telescopes~\cite{Baryakhtar:2017dbj,Acevedo:2019agu,Dasgupta:2020dik}, would provide significant sensitivity to DM-absorbed heating.  In Fig.~\ref{fig:result}, we show the sensitivity on the DM absorption cross section that can be achieved by comparing the cooling rate of such a neutron star against the predicted heating rate (dashed \textcolor{orange}{orange} line). The resulting sensitivity curve is notably flat across the dark matter mass range considered here — a direct consequence of the fact that the heating rate scales as $\dot{E} \sim \Gamma_{\rm abs} \times m_\chi$, where the increase in deposited energy per absorption event is precisely offset by the decrease in the DM number flux at higher masses. At lower DM masses, $m_{\chi} \lesssim 100$\, MeV, however, Pauli blocking of the target electrons becomes important, linearly weakening the resulting sensitivity. Strikingly, the neutron star sensitivity surpasses all the solar constraints across the entire mass range, making future cold neutron star observations the most powerful astrophysical probe of DM absorption mechanism. We further note that DM absorption offers a conceptual advantage over conventional dark kinetic heating~\cite{Baryakhtar:2017dbj}, where only the acquired kinetic energy of the incoming DM particle, a fraction of its rest-mass energy, is transferred via elastic scattering, whereas absorption deposits the total energy.\\  
\textbf{\emph{Other Inelastic Channels:}} The dark matter absorption process considered here is one realization of a broader class of inelastic dark matter interactions with solar targets. A closely related and equally remarkable possibility is nucleon consumption induced by dark matter~\cite{Ge:2024lzy}, schematically $\chi + n \to \chi + \nu$, wherein a dark matter particle interacts with a solar nucleon, consuming it and producing a neutrino while $\chi$ itself survives in the final state. This is qualitatively distinct from our process — rather than being absorbed, $\chi$ acts as a catalyst, converting nucleon rest-mass energy into a mono-energetic neutrino. The energy of the emitted neutrino is precisely determined by kinematics,
\begin{equation}
E_\nu = \frac{m_n(m_n + 2m_\chi)}{2(m_\chi + m_n)},
\end{equation}
and the resulting line from the solar direction can be probed at Super-K in precisely the same manner as the absorption signal studied here. Much like the absorption channel studied here, this process produces a mono-energetic neutrino line from the solar direction (though at a different energy), is sensitive to non-annihilating dark matter, and remains efficient well below the evaporation threshold.  Nevertheless, a dedicated analysis of the nucleon consumption channel at Super-K  presents an interesting avenue that we leave for future work.\\
\textbf{\emph{Relevant Constraints \& Outlook:}} Throughout this work, the dark matter absorption cross section $\sigma_{\rm abs}$ is treated as a free phenomenological parameter, and the constraints derived here are therefore model-independent. Any concrete UV completion realizing the absorption process $\chi + e \to \nu + e$ will, however, be subject to a broader set of constraints~\cite{Dror:2019onn,Dror:2019dib}.\\
First and foremost, a fermionic dark matter candidate capable of inducing absorption is generically unstable, since the same operator that drives absorption also mediates the decay $\chi \to \nu + e^+ + e^-$ via crossing symmetry. In minimal realizations, where the interaction is described by a single contact operator, the requirement that $\chi$ be cosmologically long-lived is far more stringent than the astrophysical bounds derived here, and the entire parameter space probed in this work is already excluded by decay constraints. Our results are thus relevant only for non-minimal models in which the vacuum decay is suppressed well below this naive expectation.
Since the decay products include $e^+e^-$ pairs, which deposit electromagnetic energy, additional constraints can arise from CMB anisotropy measurements and diffuse X-ray and gamma-ray background measurements~\cite{Dror:2019onn,Dror:2019dib}. Further bounds can arise from collider searches, direct searches for the mediator and from overproduction of $\chi$ near Big Bang Nucleosynthesis~\cite{Dror:2019onn,Dror:2019dib}. Additionally, while elastic scattering $\chi + e \to \chi + e$ is absent at tree level in models where the mediator couples $\chi$ exclusively to $\nu$, it is inevitably generated at loop level, rendering underground direct detection experiments sensitive to $\sigma_{\rm abs}$ in a model-dependent way. A systematic study of these constraints, along with model-building strategies to evade them, is beyond the scope of the present work; nevertheless, they must be addressed in any concrete realization of the absorption process, and their interplay with $\sigma_{\rm abs}$ is an important direction for future investigation.\\
\textbf{\emph{Acknowledgments:}} We sincerely thank Joseph Bramante, Bhavesh Chauhan, Amol Dighe, Subhajit Ghosh, and Nirmal Raj for helpful exchanges. We also thank the organizers and participants of StarDust 2026 in TIFR Mumbai for valuable discussions. SB acknowledges support from the Department of Atomic Energy, Government of India, under Project Identification Number RTI-4012 during her tenure at TIFR, and the hospitality of the Saha Institute of Nuclear Physics, Kolkata during her visit in September 2026, where part of this work was carried out. SB retains her former affiliation while acknowledging her upcoming affiliation with the Kavli Institute for Astronomy and Astrophysics (KIAA), Peking University. AR acknowledges support from the Natural Sciences and Engineering Research Council of Canada (NSERC) and Arthur B. McDonald Canadian Astroparticle Physics Research Institute. Research at Perimeter Institute is supported by the Government of Canada through the Department of Innovation, Science, and Economic Development, and by the Province of Ontario.


\bibliographystyle{JHEP}
\bibliography{ref.bib}
\end{document}